\documentclass[aps,prb,reprint,superscriptaddress,floatfix]{revtex4-2}
\usepackage[T1]{fontenc}
\usepackage{amsmath}
\usepackage{graphicx}
\usepackage{fancyvrb}
\usepackage{url}
\DefineVerbatimEnvironment{codeblock}{Verbatim}{fontsize=\footnotesize,tabsize=2}
\begin{document}
\title{SOuPE: a Stevens Operator Utility Package for Everyone}
\author{E. Constable}
\affiliation{Australian Synchrotron, ANSTO, Clayton, Victoria 3168, Australia}
\affiliation{Institute of Solid State Physics, TU Wien, 1040 Vienna, Austria}
\affiliation{Universit\'e Grenoble Alpes, CNRS, Institut N\'eel, 38000 Grenoble, France}
\author{Y. Alexanian}
\affiliation{Universit\'e Grenoble Alpes, CNRS, Institut N\'eel, 38000 Grenoble, France}
\author{S. DeBrion}
\affiliation{Universit\'e Grenoble Alpes, CNRS, Institut N\'eel, 38000 Grenoble, France}
\author{R. Ballou}
\affiliation{Universit\'e Grenoble Alpes, CNRS, Institut N\'eel, 38000 Grenoble, France}
\date{30.10.2026}
\begin{abstract}
Stevens equivalent operators provide a convenient basis for expressing crystal-field
Hamiltonians within a fixed total-angular-momentum manifold $J$, using real tesseral
components and real-valued crystal-field parameters.
SOuPE (Stevens Operator Utility Package for Everyone) is a lightweight Python package
that supports the construction of rare-earth crystal-field Hamiltonians using the
open-source quantum simulation library QuTiP. It provides Stevens operators for ranks
$k=0,\ldots,6$ and orders $q=0,\ldots,k$ as native QuTiP objects, with cosine and sine
components for $q>0$. Additional utilities include operator rotations, energy-unit
conversions, and conversion of crystal-field parameters from a specified real Wybourne
convention to the Stevens convention. Operator expressions can also be exported in LaTeX
for convenient reporting.

\end{abstract}
\maketitle

\section{Introduction}\label{sec:intro}
The physics of rare earth materials remains as relevant today as it was in the early
half of the 20th century,
when materials hosting rare earth ions served as valuable model systems in the
development of quantum theories of magnetism \cite{VanVleck1978,Schlapp1932}.
This is highlighted by the critical role rare earth materials play in many modern
high-performance,
energy-efficient technologies, such as permanent magnets for renewable energy
generation, electric vehicles, industrial motors, and data storage systems
\cite{IEA2026,HerbstCroat1991}.

At the heart of this functionality
lies the $4f$ electron subshell.
The principal shell carrying $l=3$ angular momentum.
In trivalent rare-earth oxides, the $4f$ electrons,
responsible for the ion's magnetic properties, reside well within the extended $5d$ and
$6s$ orbitals that participate in
chemical bonding.
The resulting screening of the $4f$ electrons by the outer $5d$ and $6s$ orbitals
establishes an energy hierarchy, in which the localised $4f$ electrons are
well-described
by an isolated  $\mathbf{J}=|\mathbf{L}-\mathbf{S}|$ (for a $4f$ shell less than half-filled) or $\mathbf{J}=\mathbf{L}+\mathbf{S}$ (for a 4f shell more than half-filled) multiplet.
This reduction of the Hilbert space describing the electronic orbitals
 allows environmental perturbations to be
handled by carefully-chosen operators acting within that finite space.
Thus, avoiding the need to solve for the whole electronic configuration of the atom.

In rare-earth oxides, the electric potential of the surrounding ligand (or crystal)
field
forms the primary perturbation.
It acts to split the $J$-manifold into a spectrum of states, which ultimately define
functional properties
such as magnetocrystalline anisotropy \cite{Alexanian2021,HerbstCroat1991, Hutchings1964,RudowiczKarbowiak2015}.
In 1952, Stevens demonstrated that polynomials of the total-angular momentum operators
$J_x, J_y, J_z$,
could form a basis of equivalent operators, $O^m_n$, convenient for constructing the
crystal-field Hamiltonian within a fixed $J$ manifold \cite{Stevens1952}.
The Stevens equivalent operators allow for a compact representation of crystal-field
Hamiltonians, built on standard angular-momentum algebra, which automatically preserves
their transformation properties under rotations and allows the straightforward inclusion
of other small perturbations, such as Zeeman terms, within the same reduced state space.
One major caveat is that they are only valid within that fixed $J$ manifold and
therefore do not capture the full electronic Hamiltonian, which may involve couplings to
higher-energy multiplets.

The equivalent operators themselves can have quite complex expressions in terms of the
$J$ operators, particularly at high rank.
Transcription and reporting errors are common.
When constructing a crystal field Hamiltonian from the Stevens equivalent operators, it
is therefore important to consider
the correct non-commuting operator polynomials, as well as convention-dependent
definitions of the operators and their coefficients, physical units, site symmetry and
coordinate-frame orientation \cite{RudowiczKarbowiak2015,RudowiczChung2004,RudowiczMisra2025}.

Today there are many software packages available that can assist in reliably
constructing crystal field Hamiltonians for modelling rare earth systems
\cite{Scheie2020,FiorucciRavera2025,Rotter2006,Chilton2013}.
Here we present yet another one, we call SOuPE: a \textit{Stevens Operator Utility
Package for Everyone}.
SOuPE is a modest Python utility designed for compatibility with the free open-source
quantum simulation library QuTiP \cite{Johansson2012}.
It evolved over several years building off the experimental modelling presented in
references \cite{Amelin2020,Alexanian2021,Alexanian2023}.

The motivation was to provide a reliable utility for the reproducible construction of
Stevens equivalent operators, operator rotations, coefficient convention and unit
conversions, while leveraging QuTiP to support time-resolved simulations of
crystal-field dynamics. Recent advances in generative AI-assisted software development have enabled the codebase
to be refactored, well documented, and reorganised into a publicly accessible utility
with an emphasis on readability and community contribution.

SOuPE is available at \url{https://github.com/econstable/SOuPE}
under the BSD 3-Clause licence. The version used for the calculations
reported here is release \texttt{v0.1.0}.

\section{Stevens operator equivalents}\label{sec:theory}

\begin{figure*}[t]
\centering
\includegraphics[width=0.75\textwidth]{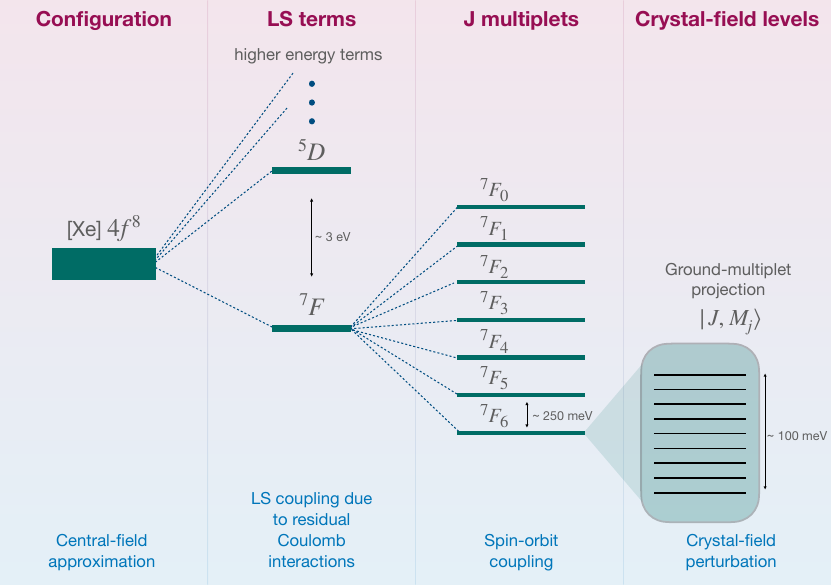}
\caption{Example energy hierarchy of a rare earth ion: Tb$^{3+}$. Approximate energy scales are adapted from
Refs.~\cite{Princep2015,LiZhu2022}. The level positions and spacings are
schematic depictions only.}
\label{fig:tb-energy-scheme}
\end{figure*}

For rare-earth ions in a crystal environment, the physical interactions affecting the
unpaired electrons span several energy scales (see Fig.~\ref{fig:tb-energy-scheme}).
The full physical Hamiltonian can be expressed as \cite{RudowiczKarbowiak2015},
\begin{equation}
	H=H_{\mathrm{K}}+H_{\mathrm{es}}+H_{\mathrm{SO}}+H_{\mathrm{SS}}+H_{\mathrm{CF}}.
\end{equation}
Where $H_{\mathrm{K}}$ represents the kinetic energy of the electrons,
$H_{\mathrm{es}}$ the electrostatic (or Coulomb) interactions within the ion,
$H_{\mathrm{SO}}$ the spin-orbit coupling, $H_{\mathrm{SS}}$ spin-spin coupling and
$H_{\mathrm{CF}}$ the crystal- (or ligand-) field potential.
The orbital Hamiltonian $H_{\mathrm{orb}} = H_{\mathrm{K}}+H_{\mathrm{es}}$ can be approximated by a Hartree--Fock central self-consistent-field Hamiltonian $H_{\mathrm{HF-CSCF}}$, yielding the electronic configuration $nl^N$, where $n$, $l$, and $N$ denote the
principal quantum number, orbital angular momentum quantum number, and number of
electrons occupying the shell, respectively.
 The residual interaction $H_{\mathrm{res}}=H_{\mathrm{orb}}-H_{\mathrm{HF-CSCF}}$ 
 then splits that configuration into ${}^{2S+1}L$ ``LS'' terms \cite{RudowiczKarbowiak2015}.
In contrast to transition-metal ions, for which the subsequent energy hierarchy is
$E_{\mathrm{CF}} > E_{\mathrm{SO}}$, the combination of a larger atomic number and
buried $4f$ shell of rare-earth ions results in $E_{\mathrm{SO}} > E_{\mathrm{CF}}$.
As such, within the Russell--Saunders coupling approximation, the ${}^{2S+1}L$ terms are
first split by the spin-orbit interaction into ${}^{2S+1}L_J$ multiplets, and then by
the crystal-field potential acting on each multiplet. Here, $S$, $L$, and $J$ denote the
total spin, orbital, and angular momentum quantum numbers, respectively
\cite{Stevens1952,RudowiczKarbowiak2015}.

The spin-orbit splitting is typically of the order $10^2$--$10^3$~meV \cite{LiZhu2022}
, while crystal-field splittings are typically between  $1$--$10^2$~meV \cite{Princep2015}.
This separation of
energy scales justifies projecting the
full Hamiltonian onto the ground ${}^{2S+1}L_J$ multiplet when describing the single-ion
magnetic properties of rare-earth systems. At this energy scale, spin-spin interactions
are generally much weaker and often neglected or treated as a small perturbation.

The resulting ground ${}^{2S+1}L_J$ multiplet is described by a finite manifold
$\{\lvert J,M_J\rangle\}$ of dimension $2J+1$, within which all operators can be
represented as $(2J+1)\times(2J+1)$ matrices.
Stevens demonstrated that the crystal-field interactions within this manifold may be
conveniently represented by the operator basis $O_k^q$, known as the Stevens
operator equivalents \cite{Stevens1952,Hutchings1964}
In the absence of other perturbations, the projected Hamiltonian becomes
\begin{equation}
	H_{\mathrm{CF}}^{\mathrm{Stevens}}
	=\sum_{k,q} B_k^q O_k^q,
	\label{eq:hcef}
\end{equation}
where $O_k^q$ are polynomials in $J_z$ and $J_{\pm}=J_x\pm iJ_y$.
The sum includes the axial, cosine and sine components. For example,
\begin{equation}
	O_2^0=3J_z^2-J(J+1)I,\qquad
	O_4^3(c)=\frac{1}{4}
	\left\{J_z,J_+^3+J_-^3\right\}.
\end{equation}
 where the curly brackets represent anti-commutation.
 
The Stevens operator equivalents belong to the class of real tesseral operators,
which are the operator equivalents of the tesseral harmonics used to describe the
angular dependence of crystal-field potentials.
The use of tesseral rather than complex spherical harmonics has the convenience of
giving a real-valued
representation of the crystal-field potential and corresponding crystal-field
parameters \cite{RudowiczMisra2025, RudowiczKarbowiak2015,Alexanian2021}.

The $k$ index denotes the operator rank. Crystal-field interactions permit only
even values of $k$ owing to parity, while the expansion is limited to $k\leq 2l$.
For $4f$ ions ($l=3$), the allowed ranks are therefore $k=0,2,4,$ and $6$, representing
monopole, quadrupole, hexadecapole and hexacontatetrapole contributions respectively
\cite{Hutchings1964,Alexanian2021}.
The tensor component index $q$ labels the angular components of a rank-$k$
tensor operator. Within the tesseral representation, only $q=0,\ldots,k$ are
required, since the cosine ($c$) and sine ($s$) operators are formed from
linear combinations of the $\pm q$ components. In complex tensor formalisms,
such as the Wybourne formalism discussed below, the full range
$-k\le q\le k$ is retained explicitly.
The coefficients $B_k^q = A_k^q \langle r^k\rangle \theta_k$ encode the strength of each
operator and are defined by
material specific information.
Specifically, $A_k^q$ describes the crystal-field environment of the ion,
$\langle r^k\rangle$ the radial extent of the $4f$ shell, and the Stevens
factor $\theta_k$, a reduced matrix element that deals with the restriction to a specific $J$ manifold \cite{Alexanian2021, Hutchings1964}.

Importantly the $B_k^q$ coefficients are not fundamental observables.
Without explicit definitions, different
choices of operator normalisation and coefficient conventions can lead to very
different numerical parameter values while describing the same physical
Hamiltonian \cite{RudowiczKarbowiak2015,Alexanian2021}.
The situation is further complicated by alternative operator conventions,
such as the Wybourne formalism, which is defined in the complex spherical tensor basis,
\begin{equation}
	H_{\mathrm{CF}}^{\mathrm{Wybourne}}
	=
	\sum_{k,q} \mathcal{B}_q^k C_q^k,
\end{equation}
where $C_q^k$ are spherical tensor operators and $\mathcal{B}_q^k$ now denotes
complex Wybourne coefficients, not to be confused with the Stevens coefficients of Eq. \ref{eq:hcef}
\cite{Alexanian2021,FiorucciRavera2025}.
Unlike Stevens formalism, the Wybourne formalism is not restricted to a fixed $J$
manifold and can
therefore be applied to descriptions involving intermultiplet mixing and the full
electronic configuration space \cite{FiorucciRavera2025}.
As such, it is often adopted by spectroscopic communities whereas the Stevens formalism
is common for studies of magnetic properties where the restriction to a single ground manifold $J$
remains a valid approximation.
Nevertheless, because the two formalisms provide equivalent descriptions of
the crystal-field interaction, a one-to-one correspondence exists between
their coefficients within a fixed $J$ manifold.

Specifically, the real Wybourne convention uses the tesseral combinations \cite{RudowiczKarbowiak2015}
\begin{equation}
	\begin{aligned}
		W_0^k &= C_0^k,\\
		W_q^k(c) &= C_{-q}^k+(-1)^q C_q^k,\\
		W_q^k(s) &= i\left[C_{-q}^k-(-1)^q C_q^k\right],
		\qquad q>0,
	\end{aligned}
\end{equation}
without a $1/\sqrt{2}$ normalisation factor. Each positive order therefore
has two real coefficients, $L_q^k(c)$ and $L_q^k(s)$, multiplying the cosine
and sine components, respectively. Their relation to the complex spherical
Wybourne coefficients is
\begin{equation}
	\begin{aligned}
		L_q^k(c)
		&= \frac{\mathcal{B}_{-q}^k+(-1)^q\mathcal{B}_q^k}{2},\\
		L_q^k(s)
		&= \frac{\mathcal{B}_{-q}^k-(-1)^q\mathcal{B}_q^k}{2i}.
	\end{aligned}
\end{equation}
For $q=0$, there is only the axial coefficient,
$L_0^k=\mathcal{B}_0^k$. Hermiticity requires
$\mathcal{B}_{-q}^k=(-1)^q(\mathcal{B}_q^k)^*$ in the
Condon--Shortley convention, ensuring that these tesseral coefficients
are real.

Within a fixed $J$ manifold and using the same coordinate frame, the
conversion to Stevens coefficients applies separately to each real component:
\begin{equation}
	B_k^{q,\mathrm{Stevens}}(a)
	=\theta_k\lambda_k^q L_q^k(a),
	\qquad a=c,s,
	\label{eq:real-wybourne-conversion}
\end{equation}
with the component label omitted for $q=0$.
Here $\lambda_k^q$ accounts for the different angular normalisations of
the operators, while $\theta_k$ is the ion-dependent Stevens projection
factor \cite{RudowiczKarbowiak2015,Amelin2020,Alexanian2021,Alexanian2023}.

The $\lambda_k^q$ factors are listed in Table~\ref{tab:lambda}. Examples of the ion
dependent Stevens factors for Tb$^{3+}$ are shown in
Table~\ref{tab:theta}. The tabulated $\lambda_k^q$ are positive for the stated real combinations,
with Condon--Shortley phases. Their signs depend
on these choices. Both cosine and sine phases must be checked when importing
coefficients from another convention. Coefficients must be transformed
together with their operators and local axes.

\begin{table*}[t]
	\centering
	\small
	\begin{tabular}{c|ccccccc}
		$k\backslash q$ & 0 & 1 & 2 & 3 & 4 & 5 & 6 \\
		\hline
		2 & $1/2$ & $\sqrt{6}$ & $\sqrt{6}/2$ & & & & \\
		4 & $1/8$ & $\sqrt{5}/2$ & $\sqrt{10}/4$ & $\sqrt{35}/2$
		& $\sqrt{70}/8$ & & \\
		6 & $1/16$ & $\sqrt{42}/8$ & $\sqrt{105}/16$ & $\sqrt{105}/8$
		& $3\sqrt{14}/16$ & $3\sqrt{77}/8$ & $\sqrt{231}/16$ \\
	\end{tabular}
	\caption{Angular-normalisation factors $\lambda_k^q$ for the real tesseral
coefficient conversion $B_k^q=\theta_k\lambda_k^q L_q^k$ defined above.
The pyrochlore subset is tabulated in
Refs.~\cite{Amelin2020,Alexanian2023} additional orders have been cross-checked with the McPhase manual~\cite{Rotter2012}.}
	\label{tab:lambda}
\end{table*}

\section{The SOuPE software package}
At its heart, SOuPE is a lightweight, modular Python package for constructing Stevens equivalent operators as QuTiP quantum objects (\texttt{Qobj}). QuTiP is a widely used open-source framework for simulating quantum systems, with \texttt{Qobj} providing a common representation for operators and quantum states \cite{Johansson2012}. 
While QuTiP provides angular-momentum generators, as of QuTiP~5.3 no native Stevens-operator constructor is offered \cite{QuTiPDevelopers2026}.
SOuPE supplies these operator polynomials as QuTiP \texttt{Qobj} instances.
Constructing Stevens operators in SOuPE can therefore leverage QuTiP's numerical linear-algebra and time-evolution routines, enabling crystal-field Hamiltonians to be readily employed in simulations of quantum dynamics and applied-field phenomena.

Specifically, SOuPE implements the theoretical framework described in
Sec.~\ref{sec:theory}, providing all 49 real tesseral
Stevens operator components spanning ranks $k=0$--$6$.
In addition to operator generation, the package includes
utilities for operator rotations, conversion from the specified real Wybourne convention to Stevens coefficients for ranks $k=2,4,6$,
 and
energy-unit transformations between meV, cm$^{-1}$, and K.
The principal
components of the package are outlined below.

\subsection{Operator Generation}

SOuPE provides two interfaces for constructing Stevens operators.
Individual operators can be generated using the
\texttt{soupe.operator} function:
\begin{codeblock}
import soupe

O20 = soupe.operator(J=6, k=2, q=0)
O43 = soupe.operator(J=6, k=4, q=3, component="c")
\end{codeblock}
Here, \texttt{J} denotes the angular momentum quantum number,
\texttt{k} the operator rank, and \texttt{q} the order, with
$0 \leq k \leq 6$ and $0 \leq q \leq k$.
For $q>0$, the cosine or sine tesseral component must be
specified using \texttt{component="c"} or
\texttt{component="s"}, respectively. For $q=0$, the component
argument is omitted.

Alternatively, \texttt{soupe.operators} (note the pluralisation) creates a reusable
\texttt{OperatorSet} for a fixed angular momentum:
\begin{codeblock}
ops = soupe.operators(J=6)
\end{codeblock}
Individual operators are then obtained through its
\texttt{operator} method. This interface reuses the underlying
angular momentum operators and cached intermediate results
when constructing multiple Stevens operators.

Both interfaces accept any finite, nonnegative integer or
half-integer $J$ and return operators acting on a Hilbert space
of dimension $2J+1$. The operators use the ordered basis
$\lvert J,m\rangle$, with $m=J,J-1,\ldots,-J$, and units in
which $\hbar=1$.

Crystal-field Hamiltonians can be assembled directly as
linear combinations of these operators. For example,
\begin{codeblock}
H = -0.26 * O20 + 0.0045 * O43
\end{codeblock}
Equivalently, using the reusable operator set,
\begin{codeblock}
H = (
-0.26 * ops.operator(2, 0)
+ 0.0045 * ops.operator(4, 3, component="c")
)
\end{codeblock}
Ion-dependent factors and energy units are incorporated into
the coefficients rather than the operator matrices. If the
coefficients above are expressed in meV, the resulting
Hamiltonian has the same energy unit.

Because the Hamiltonian is itself a QuTiP \texttt{Qobj}, 
it can be manipulated and analysed directly using QuTiP
routines. For example its
energy eigenvalues can be calculated using:
\begin{codeblock}
energies = H.eigenenergies()
\end{codeblock}
The resulting eigenvalues are expressed in the energy unit
of the Hamiltonian coefficients.

\subsection{Coordinate Transformations}
Typically, crystal-field operators are defined relative to local
coordinate axes, while applied magnetic fields and other
experimental quantities are often specified in a global laboratory frame.

To assist with consistent coordinate
transformations SOuPE provides rotation utilities based on the intrinsic ZYZ
Euler-angle convention \cite{Alexanian2021}. 
Specifically, an operator $O$ is transformed according to
\begin{equation}
	O' = U O U^\dagger,
\end{equation}
where
\begin{equation}
	U =
	\exp(-i\alpha J_z)
	\exp(-i\beta J_y)
	\exp(-i\gamma J_z),
\end{equation}
and $\alpha$, $\beta$, and $\gamma$ are the Euler angles.
This expression defines an active rotation of the operator
within the fixed Hilbert-space basis.

The corresponding unitary operator can be constructed using
\texttt{soupe.rotation\_operator}:
\begin{codeblock}
U = soupe.rotation_operator(
6, 30, 40, 50, degrees=True
)
O_rot = U * O * U.dag()
\end{codeblock}
The first argument specifies $J$, followed by the three Euler
angles. The default angle is in radians, by setting \texttt{degrees=True}
they can be given in degrees.

At $\beta=0$ or $\pi$, the first and third Euler angles are
not independently determined by the orientation. This
coordinate singularity, or so-called \textit{gimbal lock}, does
not invalidate the rotation itself.

In principle, a future extension could allow orientations to be specified
directly through local coordinate axes or rotation matrices,
avoiding gimbal lock and the need to extract Euler angles.
	
\subsection{Coefficient Conventions and Unit Handling}
As discussed in Sec.~\ref{sec:theory}, different research communities commonly express crystal-field
Hamiltonians using different coefficient conventions.
A simple means of converting between these conventions
therefore assists when comparing results with published parameters.

In particular, for ranks $k=2,4,6$, coefficients in the real
Wybourne convention can be converted to Stevens
coefficients according to equation \ref{eq:real-wybourne-conversion}. The normalisation factors $\lambda_{kq}$ are
listed in Table~\ref{tab:lambda} and included in the SOuPE package.

The Stevens factors $\theta_k$ depend on the ion and its
angular momentum multiplet. These must be supplied explicitly.
SOuPE does not currently infer them from the ion
identity, although this may be an interesting future upgrade path. 
The input coefficients must follow the real
Wybourne normalisation and phase convention defined in
Sec.~\ref{sec:theory}.

Conversion is performed using
\texttt{soupe.real\_\allowbreak wybourne\_\allowbreak to\_\allowbreak stevens}. For example, using
$\theta_2=-1/99$ for the ground $J=6$ multiplet of
Tb$^{3+}$:
\begin{codeblock}
B = soupe.real_wybourne_to_stevens(
{(2, 0, None): 51.4},
theta={2: -1 / 99},
)
\end{codeblock}
Dictionary keys specify the rank, order, and tesseral
component, with \texttt{None} used for $q=0$. The returned
dictionary contains Stevens coefficients with the same keys.
The conversion preserves the energy unit of the input
coefficients. Worked examples for Tb$^{3+}$ are included
with the package.

Energy-unit conversion is handled separately through
\texttt{soupe.convert\_energy}, which accepts scalar values
or arrays:
\begin{codeblock}
wavenumber = soupe.convert_energy(
1.67, from_unit="meV", to_unit="cm^-1"
)
kelvin = soupe.convert_energy(
[0, 1.67], from_unit="meV", to_unit="K"
)
\end{codeblock}
The supported units are millielectronvolts (\texttt{meV}),
spectroscopic wavenumbers (\texttt{cm\^{}-1}), and energy
expressed as $E/k_{\mathrm B}$ (\texttt{K}).
Conversions use the relations $E=hc\tilde{\nu}$ and
$E=k_{\mathrm B}T$, evaluated using exact SI values of the
physical constants. Thus, an energy of $1$~meV corresponds
to approximately $8.06554$~cm$^{-1}$ or $11.60452$~K.

\subsection{LaTeX export}

Incomplete reporting of operator definitions, coefficient
conventions, and Hamiltonian terms can create ambiguity
when comparing crystal-field models and hinder the
reproduction of published results \cite{RudowiczKarbowiak2015}. 
Explicit documentation
of the formalism and operators used therefore supports
clear communication and reproducibility.

To help facilitate this, SOuPE provides a utility
for exporting operator definitions as LaTeX expressions
for direct inclusion in manuscripts and reports.
Selected operators or the complete set can be exported
using the command-line interface:
\begin{codeblock}
uv run soupe latex --ops "[O_2_0,O_4_3_c]" -o selected.tex
uv run soupe latex --ops ALL -o stevens_operators.tex
\end{codeblock}
Operator identifiers specify the rank, order, and, where
applicable, the cosine or sine component. The exported
expressions use the notation $O_k^q$.

These expressions are generated from the implemented
operator definitions, providing documentation consistent
with the code. They do not constitute an independent
validation of those definitions.

\section{Example: $\mathrm{Tb_2Ti_2O_7}$}\label{sec:example}

Two worked examples are provided with the SOuPE repository
to demonstrate operator generation, coefficient-convention
conversion, energy-unit conversion, and Euler rotations.
Both examples feature crystal-field parameters for Tb$^{3+}$ within the
rare-earth pyrochlore $\mathrm{Tb_2Ti_2O_7}$, taken from
Refs.~\cite{Amelin2020,Alexanian2021,Alexanian2023}.
The examples construct independent-ion crystal-field and
applied magnetic field Zeeman Hamiltonians 
 using QuTiP routines to calculate
their eigen states and energy spectra.

The results shown here, when compared to the corresponding
published results calculated using a different code base
implemented in \textit{Mathematica}, provide a simple
validation of the SOuPE implementation and illustrate how the
package utilities can be combined in a practical
calculation. It should be noted that these examples do not constitute a comprehensive
validation against the literature of rare-earth systems nor a benchmark of
computational performance.

The crystal electric field description and subsequent energy spectrum of Tb$_2$Ti$_2$O$_7$ 
have been the subject of considerable research attention for a number of years now \cite{Gardner1999,Gingras2000}.
This interest largely stems from the unusual magnetic properties of the
material including persistent spin fluctuations \cite{Gardner2001,Molavian2007},
magnetoelastic coupling \cite{Fennell2014,Guitteny2013,Constable2017} 
, and quadrupolar correlations \cite{Takatsu2016,Alexanian2023}
at low
temperatures.

\begin{figure}[htbp]
\centering
\includegraphics[width=0.8\linewidth]{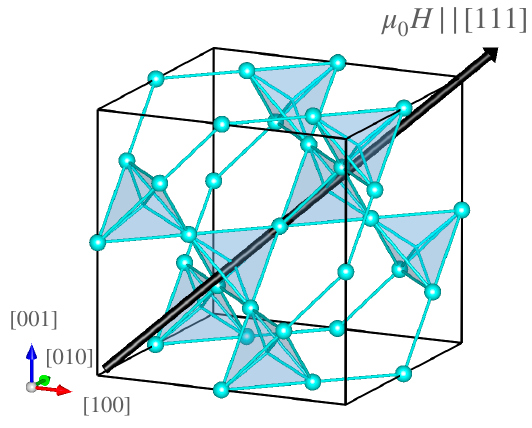}
\caption{Tb$^{3+}$ sublattice in the pyrochlore unit cell of
Tb$_2$Ti$_2$O$_7$, showing the network of corner-sharing tetrahedra.
An applied field vector is shown along the global cubic $[111]$ direction.}
\label{fig:tto-cell}
\end{figure}

The origin of this behaviour is generally
attributed to the interplay between the geometrically
frustrated network of corner-sharing tetrahedra formed by
the Tb$^{3+}$ ions in the pyrochlore lattice (see Fig.~\ref{fig:tto-cell}) and the
single-ion crystal-field scheme. In particular, the
crystal-field spectrum supports an approximately Ising-like
ground-state doublet separated by a relatively small energy
gap from the first excited doublet. Moreover, because
Tb$^{3+}$ is a non-Kramers ion, these doublets are not
protected by Kramers' theorem, making them particularly
susceptible to symmetry-breaking perturbations and
magnetoelastic interactions.

In the Stevens convention, the crystal-field Hamiltonian for
Tb$^{3+}$ in the local $D_{3d}$ crystal-field environment of 
Tb$_2$Ti$_2$O$_7$ is given by,

\begin{equation}
\begin{aligned}
 H_{\mathrm{CF}} ={}& B_2^0 O_2^0 + B_4^0 O_4^0 + B_4^3 O_4^3(c)\\
 &+ B_6^0 O_6^0 + B_6^3 O_6^3(c) + B_6^6 O_6^6(c).
\end{aligned}
\end{equation}
For this local-frame convention, the nonzero-$q$ operators in this expression
are cosine components; the sine coefficients vanish.
The crystal-field parameters reported in
Refs.~\cite{Amelin2020} and \cite{Alexanian2021}, expressed
in the Stevens and Wybourne conventions respectively, are
shown in Table~\ref{tab:parameters}. Direct
comparison between these parameter sets requires conversion
between the two operator conventions.

The conversion indicated in the last column of Table~\ref{tab:parameters} is performed using the
\texttt{soupe.real\_\allowbreak wybourne\_\allowbreak to\_\allowbreak stevens} utility, which
implements the transformation factors listed in
Table~\ref{tab:lambda} and the
appropriate Stevens factors given in
Table~\ref{tab:theta}, adapted from
Ref.~\cite{Alexanian2021}.

\begin{table}[tbp]
\centering
\footnotesize
\setlength{\tabcolsep}{1.5pt}
\begin{tabular}{ccrrr}
\hline
$k$ & $q$ & \shortstack{Stevens convention\\Amelin et al.~\cite{Amelin2020}\\$B_k^q$
(meV)}
& \shortstack{Wybourne convention\\Alexanian et al.~\cite{Alexanian2023}\\$L_q^k$ (meV)}
& \shortstack{Converted Stevens\\Alexanian input\\$B_k^q$ (meV)}
\\
\hline
2 & 0 & $-0.26$ & $51.4$ & $-0.259596$ \\
4 & 0 & $0.0045$ & $295$ & $0.00451485$ \\
4 & 3 & $-0.041$ & $114$ & $0.0412876$ \\
6 & 0 & $-4.5\times10^{-6}$ & $64.6$ & $-4.52690\times10^{-6}$ \\
6 & 3 & $-0.00012$ & $-84.2$ & $0.000120922$ \\
6 & 6 & $-0.00014$ & $129$ & $-0.000137393$ \\
\hline
\end{tabular}
\caption{Crystal-field parameters for Tb$^{3+}$ in Tb$_2$Ti$_2$O$_7$:
published Stevens coefficients from Amelin et al.~\cite{Amelin2020},
real Wybourne inputs $L_q^k$ from Alexanian et al.~\cite{Alexanian2023},
and their conversion to Stevens coefficients using
$B_k^q=\theta_k\lambda_k^q L_q^k$ and Tables~\ref{tab:lambda} and
\ref{tab:theta}. All coefficients are in meV; nonzero-$q$ entries are
cosine components. The final column is calculated and rounded to six
significant figures. An important note is that the two source sets used different local frames. Hence,
the order-three signs must be paired with the corresponding axes.}
\label{tab:parameters}
\end{table}

\begin{table}[htbp]
	\centering
	\begin{tabular}{ccc}
		\hline
		Rank $k$ & Stevens-factor & Tb$^{3+}$, $J=6$ \\
		\hline
		2 & $\theta_2$ & $-1/99$ \\
		4 & $\theta_4$ & $2/16335$ \\
		6 & $\theta_6$ & $-1/891891$ \\
		\hline
	\end{tabular}
	\caption{Stevens projection factors $\theta_k$ for the Tb$^{3+}$
ground ${}^{7}F_6$ multiplet ($J=6$), as tabulated in the
Supplementary Material of Ref.~\cite{Alexanian2023}.}
	\label{tab:theta}
\end{table}

The corresponding first four eigenstates for each parameter
set are shown in Tables~\ref{tab:states-amelin2020} and
\ref{tab:states-alexanian2023}. The two parameter sets give similar low-energy spectra, with small differences from the supplied numerical parameters. Wavefunction signs must be compared in matched local frames and a common doublet basis.

\begin{table}[tbp]
\centering
\footnotesize
\setlength{\tabcolsep}{2.5pt}
\begin{tabular}{r rrrr}
\hline
$M_J$ & $\psi_0$ & $\psi_1$ & $\psi_2$ & $\psi_3$ \\
\hline
6 & 0 & 0 & 0 & 0 \\
5 & +0.352117 & 0 & 0 & +0.886191 \\
4 & 0 & +0.908770 & +0.377528 & 0 \\
3 & 0 & 0 & 0 & 0 \\
2 & +0.187037 & 0 & 0 & +0.242293 \\
1 & 0 & +0.123162 & +0.115900 & 0 \\
0 & 0 & 0 & 0 & 0 \\
-1 & -0.123162 & 0 & 0 & +0.115900 \\
-2 & 0 & +0.187037 & -0.242293 & 0 \\
-3 & 0 & 0 & 0 & 0 \\
-4 & +0.908770 & 0 & 0 & -0.377528 \\
-5 & 0 & -0.352117 & +0.886191 & 0 \\
-6 & 0 & 0 & 0 & 0 \\
\hline
$E_n-E_0$ (meV) & 0.000000 & 0.000000 & 1.673760 & 1.673760 \\
$E_n-E_0$ ($\mathrm{cm}^{-1}$) & 0.000000 & 0.000000 & 13.499785 & 13.499785 \\
\hline
\end{tabular}
\caption{Calculated zero-field amplitudes $\langle J=6,M_J|\psi_n\rangle$
for the lowest two doublets using the Amelin parameters in
Table~\ref{tab:parameters}, with no vibronic terms.
Within each degenerate doublet, states diagonalise projected local $J_z$
in ascending order. The largest amplitude is chosen real and positive.
Amplitudes and relative energies are rounded to six decimal places.
Overall phases and the basis within a degenerate doublet are not unique.}
\label{tab:states-amelin2020}
\end{table}

\begin{table}[tbp]
\centering
\footnotesize
\setlength{\tabcolsep}{2.5pt}
\begin{tabular}{r rrrr}
\hline
$M_J$ & $\psi_0$ & $\psi_1$ & $\psi_2$ & $\psi_3$ \\
\hline
6 & 0 & 0 & 0 & 0 \\
5 & -0.345331 & 0 & 0 & +0.888428 \\
4 & 0 & +0.911739 & -0.370404 & 0 \\
3 & 0 & 0 & 0 & 0 \\
2 & +0.183922 & 0 & 0 & -0.245820 \\
1 & 0 & -0.125105 & +0.114323 & 0 \\
0 & 0 & 0 & 0 & 0 \\
-1 & +0.125105 & 0 & 0 & +0.114323 \\
-2 & 0 & +0.183922 & +0.245820 & 0 \\
-3 & 0 & 0 & 0 & 0 \\
-4 & +0.911739 & 0 & 0 & +0.370404 \\
-5 & 0 & +0.345331 & +0.888428 & 0 \\
-6 & 0 & 0 & 0 & 0 \\
\hline
$E_n-E_0$ (meV) & 0.000000 & 0.000000 & 1.669494 & 1.669494 \\
$E_n-E_0$ ($\mathrm{cm}^{-1}$) & 0.000000 & 0.000000 & 13.465376 & 13.465376 \\
\hline
\end{tabular}
\caption{Calculated zero-field amplitudes $\langle J=6,M_J|\psi_n\rangle$
for the lowest two doublets using the Alexanian parameters in
Table~\ref{tab:parameters}, with no vibronic or exchange terms.
Within each degenerate doublet, states diagonalise projected local $J_z$
in ascending order. The largest amplitude is chosen real and positive.
Amplitudes and relative energies are rounded to six decimal places.
Overall phases and the basis within a degenerate doublet are not unique.}
\label{tab:states-alexanian2023}
\end{table}

When applying an external magnetic field, the resulting Hamiltonian
within a fixed $J$ multiplet becomes
\begin{equation}
	H = H_{\mathrm{CF}} + H_{\mathrm{Zeeman}},
	\qquad
	H_{\mathrm{Zeeman}}
	= -g_J\mu_{\mathrm B}\mathbf{B}\cdot\mathbf{J},
 \label{eq:cf-zeeman}
\end{equation}
where $g_J$ is the effective magnetic factor used in the examples, $\mu_{\mathrm B}$ is the
Bohr magneton, and the angular momentum operators are
dimensionless, with $\hbar=1$.

Importantly, the crystal-field Hamiltonian is expressed in a local
coordinate frame associated with each Tb$^{3+}$ site,
while the applied field is defined in the global
cubic frame. Because the four sites of a tetrahedron have
distinct local frames, in order to express both contributions
in a common frame, the Stevens operators must be rotated
into the global cubic frame using the
\texttt{soupe.rotation\_operator} utility.
The local axes and corresponding intrinsic ZYZ Euler
angles are listed in Table~\ref{tab:frames}.

\begin{table*}[t]
	\centering
	\begin{tabular}{c c c c r r r}
		\hline
		Site
		& $\sqrt{6}\,\hat{\mathbf{x}}$
		& $\sqrt{2}\,\hat{\mathbf{y}}$
		& $\sqrt{3}\,\hat{\mathbf{z}}$
		& $\alpha$ (deg)
		& $\beta$ (deg)
		& $\gamma$ (deg) \\
		\hline
		1 & $(2,-1,-1)$   & $(0,1,-1)$  & $(1,1,1)$
		& $45$   & $54.735610$  & $-60$ \\
		2 & $(2,1,1)$ & $(0,-1,1)$  & $(1,-1,-1)$
		& $-45$  & $125.264390$ & $120$ \\
		3 & $(-2,-1,1)$   & $(0,1,1)$ & $(-1,1,-1)$
		& $135$  & $125.264390$ & $120$ \\
		4 & $(-2,1,-1)$   & $(0,-1,-1)$   & $(-1,-1,1)$
		& $-135$ & $54.735610$  & $-60$ \\
		\hline
	\end{tabular}
	\caption{Local coordinate axes of Tb$^{3+}$ ion in $Tb_2Ti_2O_7$, expressed in
        the global cubic frame, and the corresponding intrinsic ZYZ Euler angles.
        The normalised vectors are the columns of
        $R_z(\alpha)R_y(\beta)R_z(\gamma)$.
        These axes are paired with the Amelin coefficients in Table~\ref{tab:parameters}.
		The integer vectors are divided by the square-root factors
		shown in the column headings to obtain unit vectors.}
	\label{tab:frames}
\end{table*}

\begin{figure*}[t]
\centering
\includegraphics[width=0.9\textwidth]{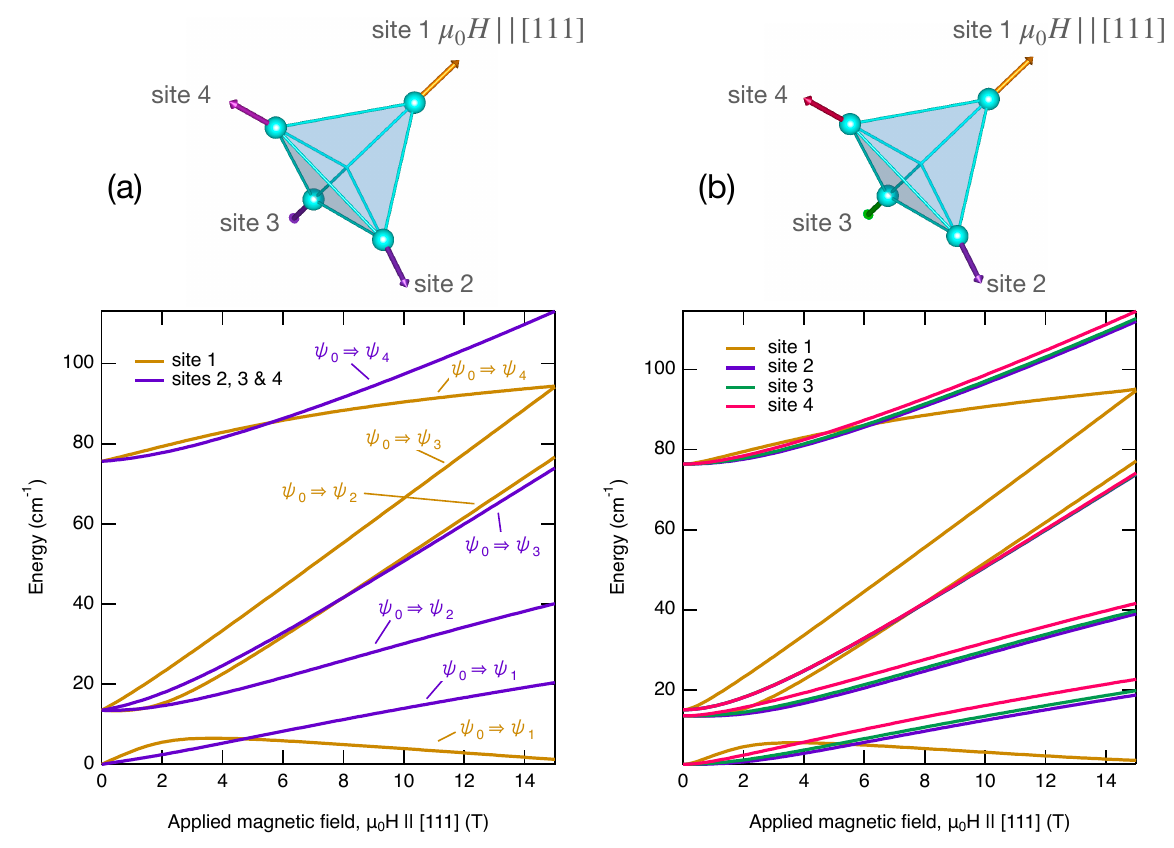}
\caption{Calculated field dependence of the excitation
	energies for a magnetic field applied along the $[111]$ direction of $Tb_2Ti_2O_7$ using the crystal-field
	parameters of Amelin et al.~\cite{Amelin2020}.
	(a) Represents the Hamiltonian of Eq.~\eqref{eq:cf-zeeman}.
	(b) Represents the same Hamiltonian including the extra symmetry breaking terms of Eq.~\eqref{eq:vibronic-terms}.
	 }
\label{fig:field-sweep}
\end{figure*}

For a field applied along the global $[111]$ direction,
the field is parallel to the local $z$ axis of site~1 while it
 makes an angle of $\arccos(-1/3)\approx109.47^\circ$
with the local $z$ axes of the other three sites as in Figs.~\ref{fig:tto-cell} and \ref{fig:field-sweep}(a).
This results in a unique spectrum for site 1 with respect to the other 3 sites.
The calculated spectra are shown in figure \ref{fig:field-sweep} (a)
with numerical values of the four lowest excited states relative
to the ground state shown in Table~\ref{tab:field-values}  for fields of 0, 5, 10, and 15~T.

In Refs.~\cite{Amelin2020,Alexanian2021} additional
symmetry-breaking contributions to the crystal-field
Hamiltonian are discussed as a result of vibronic coupling between
Tb$^{3+}$ electronic states and phonon modes. A part of these contributions can be represented
by additional rank-two Stevens terms,
\begin{equation}
	H_{\mathrm{vib}}
	= B_{21}^{(c)} O_2^{1,c}
	+ B_{21}^{(s)} O_2^{1,s},
 \label{eq:vibronic-terms}
\end{equation}
giving the effective Hamiltonian
\begin{equation}
	H = H_{\mathrm{CF}} + H_{\mathrm{vib}}
	+ H_{\mathrm{Zeeman}}.
\end{equation}

In this case, for a field along
$[111]$, the equivalence of sites~2--4 is lifted, resulting
in distinct field-dependent spectra for all four sites.
Results are shown in Fig.~\ref{fig:field-sweep}(b) using the coefficients $B_{21}^{(c)} = B_{21}^{(s)} = -9.1\times 10^-3 meV$.
This provides an additional check of the rotation
implementation, since the individual spectra are highly dependent on the
orientation of the local operators relative to the
applied field. A more detailed discussion of these spectra and their
physical interpretation can be found in
Ref.~\cite{Amelin2020,Alexanian2023}.

\begin{table*}[tp]
\centering
\small
\setlength{\tabcolsep}{3pt}
\begin{tabular}{ccrrrr}
\hline
$B$ (T) & Site & $E_1-E_0$ & $E_2-E_0$ & $E_3-E_0$ & $E_4-E_0$ \\
 & & \multicolumn{4}{c}{($\mathrm{cm}^{-1}$)} \\
\hline
0 & 1 & 0.000000 & 13.499785 & 13.499785 & 75.622691 \\
0 & 2 & 0.000000 & 13.499785 & 13.499785 & 75.622691 \\
5 & 1 & 6.268718 & 27.130639 & 38.835864 & 84.427723 \\
5 & 2 & 6.765575 & 19.650855 & 28.639322 & 83.849426 \\
10 & 1 & 3.931570 & 51.587707 & 66.390227 & 90.440540 \\
10 & 2 & 13.983415 & 30.125052 & 50.721222 & 97.382670 \\
15 & 1 & 1.225546 & 76.672452 & 94.199478 & 94.405835 \\
15 & 2 & 20.407704 & 40.110444 & 73.969913 & 113.093410 \\
\hline
\end{tabular}
\caption{Four lowest excitation energies relative to the ground state,
$E_n-E_0$ ($n=1,\ldots,4$), in cm$^{-1}$, for the Amelin parameters
of Table~\ref{tab:parameters} and a global $[111]$ field. The calculation
uses independent ions, crystal-field and Zeeman terms, and the effective
$g=1.4$ of Ref.~\cite{Amelin2020}, with no vibronic or exchange terms.
Site~1 has its local $z$ axis parallel to the field; site~2 represents the
equivalent sites~2--4. Values are rounded to six decimal places.}
\label{tab:field-values}
\end{table*}

\section{Conclusion}

Development of SOuPE began in 2022 from the need to analyse
time-resolved measurements of rare-earth oxides using
QuTiP. At that stage, it simply involved translating
Mathematica simulations associated with
Refs.~\cite{Amelin2020,Alexanian2021,Alexanian2023}
and the thesis of Y.~Alexanian~\cite{Alexanian2021}
into Python. With the subsequent aid of modern generative AI coding tools, SOuPE rapidly developed into a reusable
package for constructing Stevens operators as native QuTiP objects, rotating
local coordinate frames, and handling coefficient
conventions and energy units.

The emphasis on rare-earth systems in both the theoretical context and worked examples above
reflects the origins of the project.
With that being said, the operator construction itself applies more generally
to a specified angular momentum representation and may find use beyond the study of rare earth systems.
Applications to other systems, however, requires an
appropriate choice of the Hilbert space and effective
Hamiltonian. In these cases coefficient conversions should not be assumed
to transfer unchanged between different physical models.

SOuPE remains under development. The worked
examples provide checks against selected published
results, but validation across a broader range of
systems and conventions requires further work.
The present conversion utilities therefore address
explicitly defined conventions rather than attempting
universal conversion between crystal-field models.

Although SOuPE was named for being a ``Stevens Operator Utility
Package for Everyone,'' accommodating the full range
of conventions and applications \textit{everyone} might desire, quickly proved to be beyond
the scope of the original project. A more modest name may
therefore simply be SOUP: a ``Stevens Operator Utility
Package.'' Nevertheless, we retain the final ``E''
for its French connection, acknowledging the project's
origins at Institut Néel in Grenoble, France. The lower case `u` reflecting its connection to QuTiP.
We hope that, within its current form, the package
may be of use to others.

\section{Acknowledgements}
E.C. Acknowledges financial support from the Austrian Science Fund (FWF) during a part of SOuPE's development (project No. P32404).
Generative coding agents (Open AI: CODEX) were used during development of the SOuPE code based.

\clearpage
\bibliographystyle{apsrev4-2}
\bibliography{references_v4p1}
\end{document}